\documentclass[aps,prd,twoside,twocolumn,superscriptaddress,floatfix,nofootinbib,showpacs]{revtex4-2}

\usepackage{amsmath}
\usepackage{mathrsfs}
\usepackage{amssymb}
\usepackage{bm}
\usepackage{xcolor}
\usepackage[normalem]{ulem}
\usepackage{url}
\usepackage{graphicx}
\usepackage[large]{subfigure}
\usepackage[amssymb]{SIunits}
\usepackage{multirow}
\usepackage{booktabs}
\usepackage{natbib}
\usepackage{hyperref}
\usepackage{cleveref}
\usepackage{simpler-wick}

\newcommand{\dm}{{\rm DM}}

\begin{document}

\title{A novel probe of axion dark energy with fast radio bursts}

\author{Ke-Jia Lu}
\affiliation{Department of Astronomy, 
	University of Science and Technology of China, Hefei 230026, China}
\affiliation{School of Astronomy and Space Science, 
	University of Science and Technology of China, Hefei 230026, China}

\author{Chang Feng}
\altaffiliation{Corresponding author: changfeng@ustc.edu.cn}
\affiliation{Department of Astronomy,
	University of Science and Technology of China, Hefei 230026, China}
\affiliation{School of Astronomy and Space Science, 
	University of Science and Technology of China, Hefei 230026, China}

\author{Zi-Gao Dai}
\altaffiliation{Corresponding author: daizg@ustc.edu.cn}
\affiliation{Department of Astronomy, 
	University of Science and Technology of China, Hefei 230026, China}
\affiliation{School of Astronomy and Space Science, 
	University of Science and Technology of China, Hefei 230026, China}

\author{Filipe B. Abdalla}
\affiliation{Department of Astronomy, 
	University of Science and Technology of China, Hefei 230026, China}
\affiliation{School of Astronomy and Space Science, 
	University of Science and Technology of China, Hefei 230026, China}

\begin{abstract}

Dark energy (DE) remains a mystery in fundamental physics. Recent measurements of baryon acoustic oscillations (BAO) from optical surveys, combined with other cosmological observations, suggest that DE may be evolving in the late universe. A minimal model to realize such dynamics is to introduce a scalar field with an extremely low mass, i.e., axion dark energy. Existing standard cosmological measurements can constrain the abundance of ultralight axions but face challenges for reaching much lower fractions. In this work, we demonstrate that fast radio bursts (FRBs) can open a new avenue for probing axion DE at extremely low masses through their dispersion measures (DMs). We constrain the present-day density parameter $\Omega_a$ of ultralight axions and obtain an upper bound of $\Omega_a<1.1\times10^{-3}$ at masses around $10^{-30}{\,}\mbox{--}{\,}10^{-29}{\,}{\rm eV}$ by combining the measured FRB DMs with the standard cosmological measurements. Also, under idealized assumptions, we find that the future FRB measurements could reach a sensitivity of $\Omega_a \sim 3 \times 10^{-4}$ which is an order of magnitude better than that of the standard cosmological measurements around the unique mass window at $10^{-32}{\,}{\rm eV}$ corresponding to the FRB redshift coverage. With the rapid development of time-domain astronomy, FRBs will become a new cosmological probe to DE. 

\end{abstract}

\maketitle

\clearpage

\textbf{\textit{Introduction. --}} Fast radio bursts (FRBs) are short-duration, energetic bursts of electromagnetic (EM) waves at radio frequencies~\cite{frbfirst}. Observations of a Galactic magnetar establish that magnetars can produce FRB-like emission, although the progenitors and emission mechanisms of the full FRB population remain uncertain~\cite{revMagnetar2020}. To date, thousands of FRB events have been detected by radio telescopes around the world~\cite{chimefrb1,chimefrb2,fastfrb}. Among them, more than one hundred FRB sources have known redshifts but the rest are unknown. Repeating FRB sources have also been detected although the underlying physics is still unclear~\cite{repeatfrb}. 

The FRBs exhibit characteristic dispersion measures (DMs) due to the dispersion of EM waves in the ionized plasma along their propagation trajectories, with larger arrival-time delays at longer wavelengths~\cite{frbdm}. The FRB DM is contributed by the electron density along the line of sight (LoS). On average, the intergalactic DM is an integration of the mean electron density $\bar n_e$ at redshift $z$ along the LoS ($l$, proper distance), i.e., $\overline{\rm DM}_{\rm IGM}=\int{a \bar n_e{\,}dl}$, which can probe the expansion history if the ionized baryon fraction is known, since the mean electron density approximately follows a simple scaling as $\bar n_e(z) \sim \bar n_{e,0}a^{-3}$, where $\bar n_{e,0}$ is the averaged electron density today, $a$ is the scale factor ($a=1/(1+z)$) and $H(z)$ is the Hubble parameter. We note that the DM spatial fluctuations do exist as detected from recent CHIME FRB-galaxy cross correlations~\cite{frbcross1,frbcross2,frbcross3,frbcross4,frbcross5} since electron distributions in intergalactic medium (IGM) trace diffuse baryon populations that are also correlated with the large-scale structure, but have zero ensemble mean for unbiased sampling.  

There are other probes of the cosmological expansion history, including baryon acoustic oscillations (BAO), \hspace{0.001em} supernova distance moduli (SN), \hspace{0.001em} and cosmic chronometers (CC). However, the big distinction lies in the fact that given the estimated all-sky burst rate of around $\mathcal{O}(10^5)$ per day~\cite{frbrate}, future surveys could obtain large FRB samples and improve the precision of the $\dm\mbox{-}z$ relation which may provide sufficient signal-to-noise ratios (SNRs) to resolve small axion-DE-induced signatures, while other probes are subject to limitations such as finite survey volumes~\cite{opticalissue} or observing-time requirements~\cite{snissue}. 

The nature of dark energy is still a mystery in both cosmology and fundamental physics. Many theories have been proposed to explain the observed accelerations in the late universe and the axion DE hypothesis that offers a physically motivated mechanism is of particular interest~\cite{ade,ade2}. Axions were originally introduced to explain the QCD strong CP problem~\cite{qcdcp}. Recently, hypothetical Chern-Simons interactions between axion-like particles and electromagnetic fields have been investigated and stringent upper bounds on the photon-axion coupling $g_{a\gamma\gamma}$ have been obtained from different measurements of polarized light~\cite{cmbcb0,cmbcb1,cmbcb2,cmbcb3,frbrm,blazarpol}. On the other hand, more general ultralight axion-like particles can behave like dark matter or dark energy depending on their mass and the expansion rate. In this work, we focus on gravitational effects of the axion DE with a characteristic mass around $10^{-32}{\,}{\rm eV}$ resulting in a transition epoch of dark-energy-like to dark-matter-like within the FRB redshift coverage. In particular, standard cosmological measurements lack sufficient sensitivity in such an extremely low mass regime where the FRBs could achieve an order of magnitude improvement, potentially becoming the most sensitive probe to axion DE. 

The axions can be described by a scalar field $\phi$ with a cosine potential that was inspired by string theory~\cite{ade}. We can obtain the evolution of the axion field at different masses by solving the Klein-Gordon equation~\cite{kg}. In general the axion field was approximately frozen by Hubble friction in the very early universe and began the oscillations at an approximate epoch $a_{\rm osc}$ which depends on the expansion history and the axion mass $m_{\rm ax}$. The two stages correspond to a transition from a dark-energy-like component with an equation of state (EoS) of $w=-1$ and an energy density of $\rho_{\rm ax}\sim {\rm const}$ to a dark-matter-like component with an oscillation-averaged EoS of $w\simeq0$ and an energy density of $\rho_{\rm ax}\sim a^{-3}$~\cite{scalarevo}. Here $\Omega_a=\rho_{{\rm ax},0}/\rho_{\rm crit,0}$ denotes the present-day axion density fraction parameter. The FRB distance measurements can probe the transitions from dark-energy-like to matter-like behavior at low redshifts, and thus are well suited for the axion DE studies. 

\begin{figure*}
	\centering
	\includegraphics[width=8cm,height=8cm]{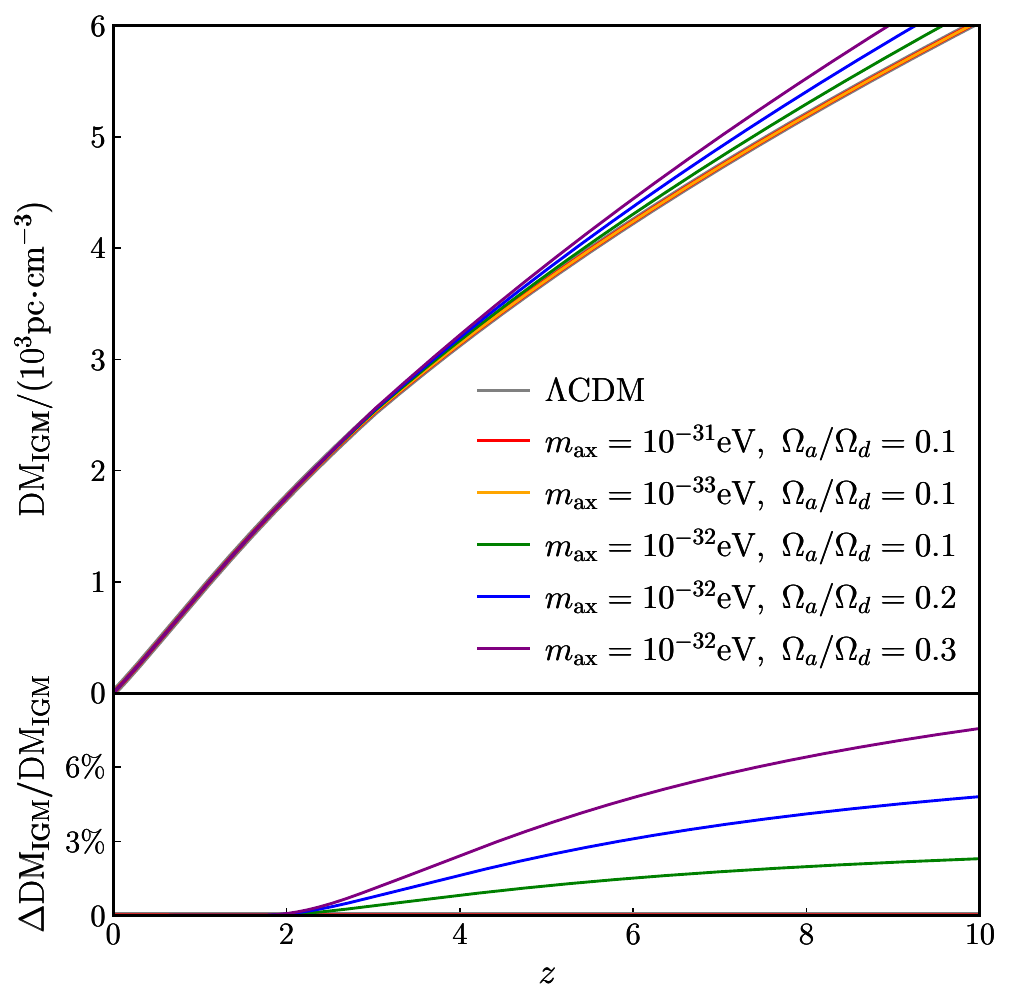}
    \includegraphics[width=8cm, height=8cm]{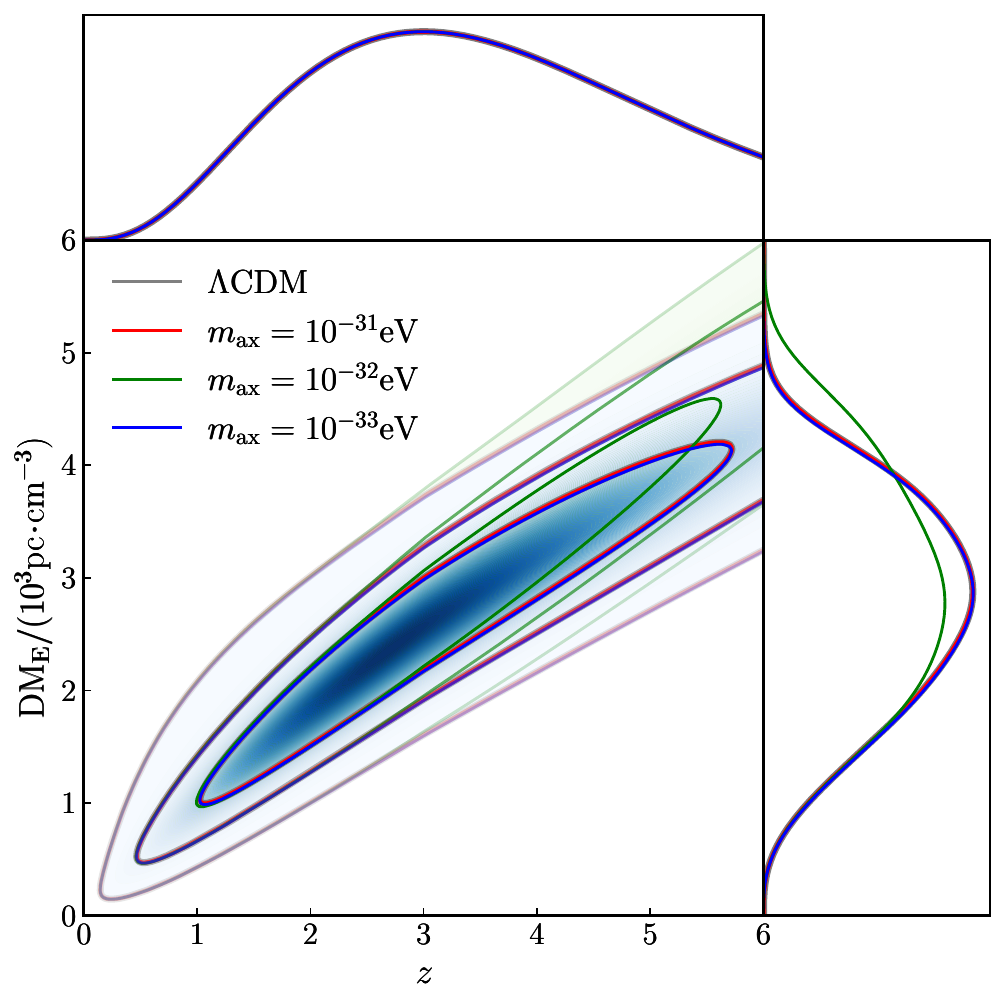}
	\caption{Impact of axion dark energy on the $\dm\mbox-z$ and $\dm$ distributions. (\textit{Left}) We calculate the evolution of ${\mathrm{DM}}_{\mathrm{IGM}}(z)$ with the fiducial parameters $h=0.6731$, $\Omega_bh^2=0.02222$, $f_{\mathrm{IGM}}=0.83$, and $\Omega_dh^2=\Omega_ch^2+\Omega_ah^2=0.1197$ at $m_{\rm ax} \ge 10^{-32}{\,}{\mathrm{eV}}$. While for $m_{\rm ax}=10^{-33}{\,}{\mathrm{eV}}$, we fix $\Omega_ch^2=0.1197$ and treat the axion as approximately cosmological-constant-like. (\textit{Right}) We draw the mock data samples $(\dm_{\rm E}, z)$ at $0 \le z \le 6$ from the probability functions for localized and nonlocalized FRBs (Eqs. (\ref{eq:MDDM}) and \ref{eq:MDNDM}) at a fixed axion energy density fraction $f_{\rm ax}=\Omega_a/\Omega_d=0.7$. Here, we assume the $\dm_{\rm HG}$ can be described by a lognormal distribution with two parameters ${\mathrm{DM}}_{\mathrm{HG}}=200{\,}{\mathrm{pc{\cdot}cm^{-3}}}$ and $\sigma_{\mathrm{HG}}=1.0$. We consider the FRB redshift distribution following $n(z) \sim z^3e^{-z/z_0}$ with $z_0=1$. The axion DE with a mass of $m_{\rm ax}=10^{-32}{\,}{\mathrm{eV}}$ can introduce characteristic features in both the $\dm\mbox{-}z$ relation and $\dm$ distributions. From innermost to outermost, the contours refer to the 1$\sigma$, 2$\sigma$ and 3$\sigma$ confidence levels, respectively.}
	\label{dmdata}
\end{figure*}

The cosmic microwave background (CMB) and geometrical measurements have been standard probes to the ultralight axions, but face challenges for exploring the extremely low masses and low energy-density fractions: 1) the CMB is dominated by the primary fluctuations at the last scattering surface and is particularly sensitive to the $10^{-28}{\,}{\rm eV}$ axions which have a transition epoch at $z=1100$~\cite{renee}. The extremely low-mass axions may alter the integrated Sachs-Wolfe (ISW) effects by adjusting decay rate of gravitational potentials~\cite{renee}. However, these effects are difficult to isolate from the primary CMB fluctuations because of cosmic variance. 2) The BAO can also probe the $10^{-32}{\,}{\rm eV}$ axions but improved constraints may require larger and more precise surveys~\cite{liuqianshuo}. 3) The low-$z$ distances can be inferred from the supernovae light curves but improving their precision requires further observations and control of systematics~\cite{snissue}. 

The FRB-based distance measurements also face some challenges because we do not directly obtain the IGM DM from observations and the observed DM is contributed by all the electrons along the trajectories of radio waves, including the Milky Way ($\dm_{\rm MW}$), the IGM ($\dm_{\rm IGM}$) and the host galaxies ($\dm_{\rm HG}$)~\cite{dmcomponents}. We have to model $\dm_{\rm MW}$ and $\dm_{\rm HG}$ contributions before analyzing the IGM DM. These uncertainties can be partially mitigated for the FRB samples. Specifically, $\dm_{\rm MW}$ can be estimated by Galactic electron-density models with associated uncertainties~\cite{dmmw_data}. In addition, the unknown $\dm_{\rm HG}$ could also vary with respect to the redshift~\cite{dmhg}. In this work, we assume that $\dm_{\rm HG}$ is independent of redshift and can be treated as a nuisance parameter, thereby accounting for $\dm_{\rm HG}$ contributions by marginalizing over a host-DM population model (Eq. \ref{eq:DM_HG}). The inferred expansion history also depends on the abundance and ionization state of free electrons in the IGM. In this work, we fix the ionization fraction by assuming an instant helium reionization at $z=3$~\cite{eric} but do vary the DM amplitude which is a product of total baryon density, baryon fraction in the IGM and the Hubble constant.

\textbf{\textit{Axion DE effects on the FRB distance measurements and DM distribution. --}} The left panel of Fig. \ref{dmdata} shows the extra $\dm_{\rm IGM}$ induced by the axion DE at different masses when the ratio $f_{\rm ax}=\Omega_a/\Omega_d$ is fixed at 0.1. The axion DE with mass $m_{\rm ax}=10^{-32}{\,}{\rm eV}$ transitions from approximately dark-energy-like behavior above $z=1.4$ to cold-dark-matter-like (CDM-like) background behavior below this redshift. Therefore, for a fixed present-day CDM-plus-axion density, a nonzero fraction of axion DE reduces the amount of CDM at earlier times, thereby reducing the background expansion rate that is mainly driven by dark matter at higher redshifts. Consequently, the $\dm_{\rm IGM}$ is larger because the lower expansion rate increases the integrated electron column density. For the models shown, this excess can be the largest when the transitioning epoch lies within the redshift space of the FRB distributions. A higher axion DE mass of $10^{-31}{\,}{\rm eV}$ or a lower mass of $10^{-33}{\,}{\rm eV}$ would result in a transitioning time outside the FRB redshift window and the background evolution becomes approximately degenerate with either CDM or a cosmological constant. Also, the $\dm_{\rm IGM}$ excess is monotonically increased by the axion abundance in the models shown. Therefore, the FRB distance measurements can be a sensitive probe to both the axion DE masses $m_{\rm ax}$ and energy density fractions $\Omega_a$. 

As seen from Fig. \ref{dmdata}, the axion DE can alter the $\dm$ distributions because it is prone to induce excess $\dm$ at higher redshifts, thereby shifting more $\dm$ toward the higher $\dm$ regime. Therefore, for the FRBs with no redshift information, we can adopt the distribution of the $\dm$ as a new observable~\cite{dmnonlocal}. 

Detecting such changes in the $\dm$ relation and distributions could provide evidence for a departure from $\Lambda$CDM, consistent with the dynamics of an ultralight scalar field, if alternative cosmological and astrophysical explanations can be excluded.

\textbf{\textit{Axion DE inference with FRB distance measurements. --}} We generate mock FRB measurements to check the constraints by the future observations with large FRB DM samples. Future radio telescopes, such as the Square Kilometre Array (SKA), could achieve a detection rate around $(2 \sim 3.4) \times 10^4{\,}{\rm sky}^{-1}{\,}{\rm day}^{-1}$ and could obtain a catalogue of $10^8$ FRBs within an 8-to-13-year observing time~\cite{skarate1, skarate2}. Thus, in this work, our benchmark tests cover scenarios with $10^6$, $10^7$ and $10^8$ FRB DM measurements. 

We assume a conservative FRB number density expressed as $n(z) \sim z^3 e^{-z/z_0}$ and approximate the intrinsic IGM DM scatter by the empirical relation $\sigma_{\rm IGM}(z)=0.2{\,}\dm_{\rm IGM}(z)z^{-1/2}$ derived from numerical simulations~\cite{eric}. Here, $z_0$ is a reference redshift which is set to one for the fiducial mocks but is varied for different models. We sample a $\dm$ population of $N$ measurements for each axion DE mass with a probability function (Eq. \ref{eq:MDDM}). In particular, we show the case for the mass of $10^{-32}{\,}{\rm eV}$ in the right panel of Fig. \ref{dmdata}. To generate the mock data for the localized FRBs (LFRBs), we also add $\dm_{\rm MW}$ and $\dm_{\rm HG}$ to the samples following the expression $\dm_{\rm obs}(z)=\dm_{\rm MW}+\dm_{\rm MW,halo}+\dm_{\rm IGM}(z)+\dm_{\rm HG}/(1+z)$. As an illustration, we show the mock data of $\dm_{\rm E}$ which is the sum of $\dm_{\rm IGM}$ and the redshifted host contribution $\dm_{\rm HG}/(1+z)$ in Fig. \ref{dmdata} where the redshift distribution and $\dm$ distribution are shown in the horizontal and vertical insets, respectively. 

To make comparison with the standard cosmological probes, we generate mock CMB power spectra $TT$, $EE$ and $TE$ for the primary temperature anisotropies $T$ and electriclike polarization $E$ within angular scales (denoted by multipole $\ell$) of $2 \le \ell \le 3000$ assuming a full-sky coverage and cosmic-variance-limited (CVL) CMB experiment. We restrict our analysis to the lensed CMB spectra and omit the separate lensing and $B$-mode likelihoods. The full covariance for these power spectra are taken into account. We generate the mock data for BAO, SN and CC at the measured redshifts assuming a Planck cosmology~\cite{pkcosmo}. As a benchmark test, we assume the errors of the mock data points are the same as the observational datasets. For the large samples of the BAO, SN, and CC measurements in the future, we assume that the covariance would be reduced by a factor of ten. 

\begin{figure}[htb]
	\centering
	\includegraphics[width=8.8cm, height=8.8cm]{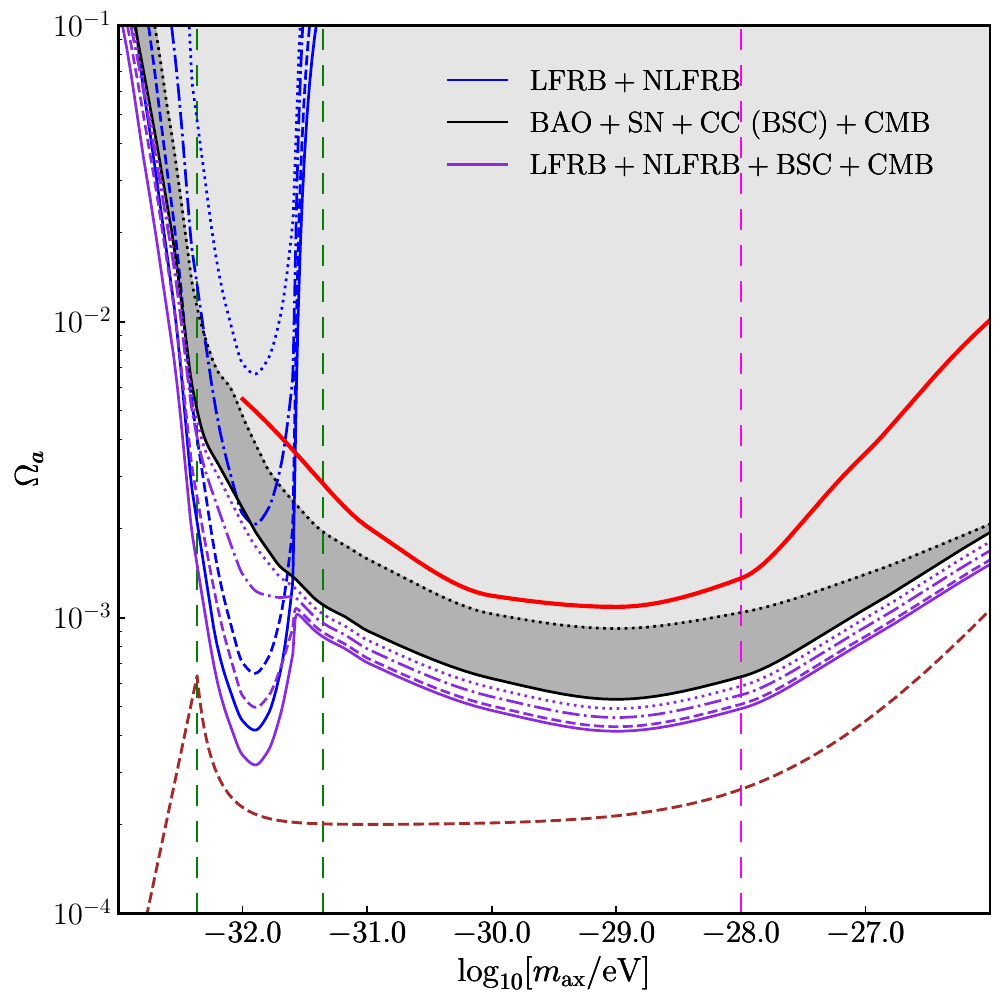}
	\caption{A unique axion mass window at $m_{\rm ax}=10^{-32}{\,}{\rm eV}$ probed by large FRB samples in the future. We show the constraints on axion DE energy density fractions $\Omega_a$ from samples of $10^6$ (dotted blue), $10^7$ (dotted and dashed blue) and $10^8$ (dashed blue) events including localized FRBs (LFRBs) and nonlocalized FRBs (NLFRBs). In these calculations, we only assume that 10\% of the samples are LFRBs with known redshifts. Instead, we can obtain a much improved upper bound in solid blue line assuming all the $10^8$ sources are LFRBs. We show the constraints from the standard probes in dotted black and red lines for the mock and observational datasets, respectively. By reducing the covariance of standard rulers by a factor of ten, we find that the constraint in solid black line is only slightly improved. However, at the mass of $10^{-32}{\,}{\rm eV}$, we can achieve a FRB constraint of $\Omega_a\lesssim 3 \times 10^{-4}$ which is about an order of magnitude better than the standard probes, potentially approaching the axion abundance (in dashed brown line) generated by the initial misalignment mechanism at a $10^{16}{\,}{\rm GeV}$ energy scale of grand unified theory (GUT).}
	\label{futureconstraints}
\end{figure}

\begin{figure}[htb]
	\centering
    \includegraphics[width=8.8cm, height=8.8cm]{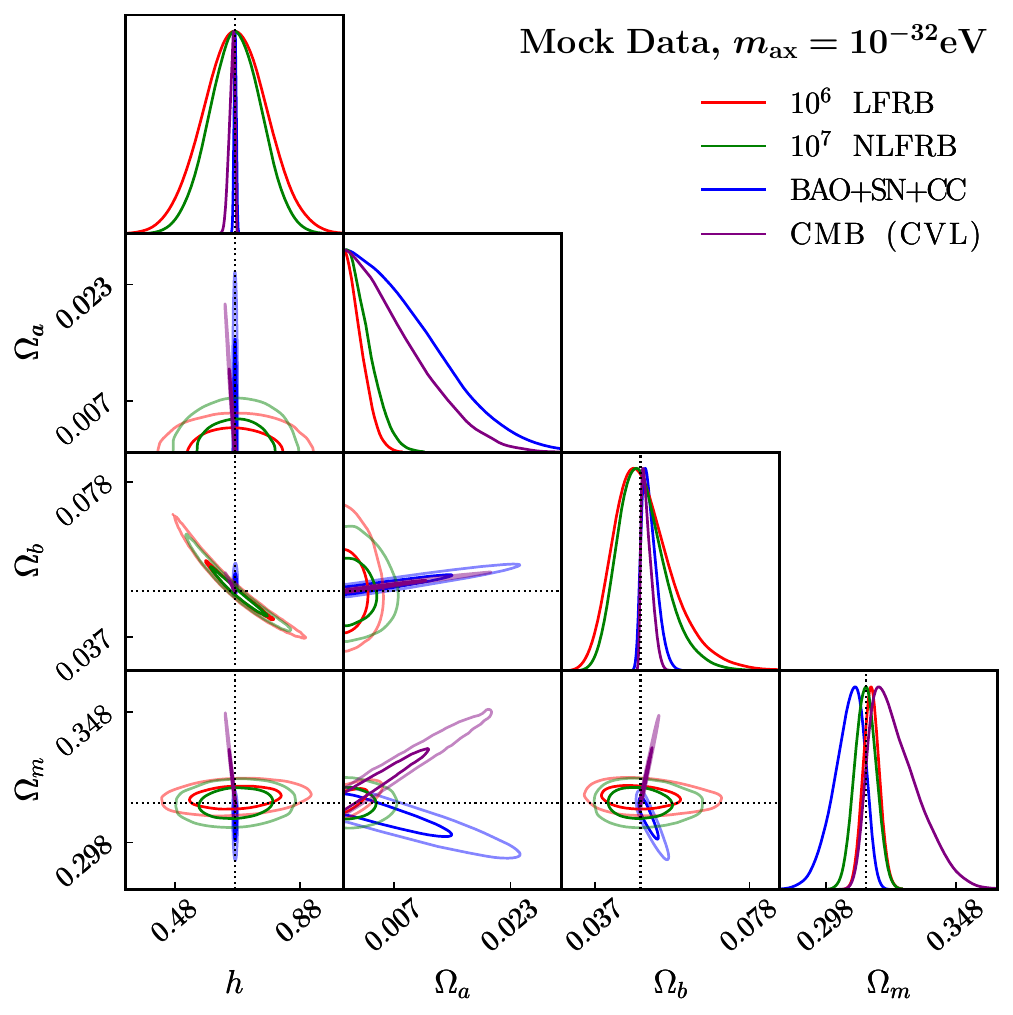}
	\caption{A detailed comparison of the constraining power achieved at $m_{\rm ax}=10^{-32}{\,}{\rm eV}$ by each dataset. The FRB-based distance measurements can effectively break the parameter degeneracies and yield much stronger constraints on the axion DE.}
	\label{futureconstraints2}
\end{figure}

We construct the likelihood function for the LFRB samples by multiplying the probability densities of individual sources, assuming independent lines of sight, i.e., 
$\mathcal{L}_{\rm LFRB}=\prod_k^N p^{\rm LFRB}_k,$
where the conditional probability density of $\dm_{\rm E}$ at a known redshift $z$ is $p_k^{\rm LFRB}(\dm_{\rm E}, z; \bm{\theta})$ (Eq. (\ref{eq:DM_E})), and $\bm{\theta}$ refers to cosmological parameters including the axion DE mass $m_{\rm ax}$ and energy-density fraction $\Omega_a$. Including the redshift distribution, the joint probability density for a FRB source with a $\dm_{\rm E}$ at a redshift $z$ becomes $G(\dm_{\rm E}, z; \bm{\theta})$ (Eq. \ref{eq:MDDM}) which is a product of both the probability of the redshift and the probability of a $\dm_{\rm E}$ at a given redshift. We can also construct the likelihood function for the non-localized FRB (NLFRB) samples by integrating the individual probabilities at different redshifts (Eq. (\ref{eq:MDNDM})), i.e., 
$\mathcal{L}_{\rm NLFRB}=\prod_k^N G'^{\rm NLFRB}_k(\dm_{\rm E}; \bm{\theta})$. 

Assuming independence of the datasets, the joint likelihood function for all the mock data is $\mathcal{L}(\bm{\hat{D}}; \bm{\theta})=\mathcal{L}_{\rm LFRB}\mathcal{L}_{\rm NLFRB}\mathcal{L}_{\rm CMB}\prod_{k=\rm BAO, SN, CC}\mathcal{L}_{k}$. We adopt the Bayesian analysis and run the Markov chain Monte Carlo analysis to construct the posterior distribution functions from $P(\bm{\theta}\!\mid\!\bm{\hat{D}})\sim \mathcal{L}(\bm{\hat{D}}; \bm{\theta})\pi(\bm{\theta})$ where $\pi$ refers to uniform priors, and $\bm{\hat{D}}$ refers to either the mock or observational datasets.

\textbf{\textit{Forecast sensitivity to axion DE. --}} We show the constraints on $\Omega_a$ at different masses in Fig. \ref{futureconstraints}. The CMB contains most of the information from the recombination era and the mass of axion DE would be $10^{-28}{\,}{\rm eV}$ if the scalar field started oscillation during the recombination. Thus, the CMB can tightly constrain the axion DE at $m_{\rm ax} \sim 10^{-28}{\,}{\rm eV}$. However, the expansion-history measurements of BAO+SN+CC contain the information from the low-$z$ universe, corresponding to much lower axion DE masses. This explains why the joint estimation can put the best upper bound at a slightly lower mass, i.e., $10^{-30}{\,}\mbox{--}{\,}10^{-29}{\,}{\rm eV}$. By combining the simulated CMB+BAO+SN+CC measurements, we can achieve an expected upper bound of $\Omega_a \sim 1 \times 10^{-3}$ around $m_{\rm ax} \sim 10^{-29}{\,}{\rm eV}$ as shown in dotted black line. Especially, the combination of CMB+BAO+SN+CC yields a forecast upper bound of $\Omega_a \sim 4 \times 10^{-3}$ at the axion DE mass $m_{\rm ax}=10^{-32}{\,}{\rm eV}$. If the observational variances of the standard distance measurements are reduced by a factor of ten (in solid black line), the upper bound from the CMB+BAO+SN+CC measurements can only be mildly decreased to $\Omega_a \sim 3 \times 10^{-3}$ at $m_{\rm ax}=10^{-32}{\,}{\rm eV}$, indicating a limited improvement capacity for this particular combination of probes. In contrast, the FRBs can further lower the upper bound by an order of magnitude, reaching a level of $\Omega_a \sim 3 \times 10^{-4}$ under the assumed independent-sightline likelihood. We note that this ultralow fraction is a statistical limit and can only be achieved when the systematic errors arising from the $\dm_{\rm MW}$, $\dm_{\rm HG}$ and instrumental effects have been successfully suppressed and the statistical uncertainties start to dominate. 

With more FRBs, we can potentially reach the abundance benchmark (in dashed brown line) that could be generated by initial misalignment mechanism at the grand-unification-scale around $10^{16}{\,}{\rm GeV}$~\cite{scalarevo}. 

In Fig. \ref{futureconstraints2}, we investigate the detailed constraining power of each dataset at $m_{\rm ax}=10^{-32}{\,}{\rm eV}$. The FRB distance measurements have distinct constraining power from other probes, thereby placing precise upper bounds on the axion density parameter. The measurements of BAO+SN+CC can trace the Hubble parameter at low-$z$ ($z<2$) universe where the axion DE would soon start oscillations after $z_{\rm osc}=1.4$, behaving like dark energy for only a short period and like matter at the background level afterwards. Increasing $\Omega_a$ is equivalent to decreasing the CDM fraction, thus, maintaining the same expansion rate in the dark energy dominated epoch requires an increase of the DE fraction $\Omega_{\Lambda}$ or a decrease of $\Omega_m$. The combined response of the BAO, SN and CC observables to the expansion history leads to an anti-correlation between $\Omega_a$ and $\Omega_m$ for the the BAO+SN+CC constraints in blue lines. 

We consider FRB DMs with a distribution at $0 \le z \le 6$. At sufficiently high redshift in this range, the background evolution is mainly driven by matter and a nonzero $\Omega_a$ will substitute a small fraction of CDM if $\Omega_d$ is fixed. Here, we follow the convention in the literature and define the total dark matter fraction as a sum of the CDM and light axions~\cite{renee}, i.e., $\Omega_d=\Omega_c+\Omega_a$, although the low-mass axions may behave like DE. At fixed $\Omega_d$, increasing $\Omega_a$ will decrease $\Omega_c$, slowing down the expansion rate of our universe. Thus, the CDM fraction has to be increased to compensate the deficit while maintaining the same expansion rate and $\Omega_a$ is correlated with $\Omega_m$ which is a sum of CDM and baryon fractions for the LFRB constraints in red lines. 

Similarly, increasing axion DE fraction and decreasing CDM fraction will delay the matter-radiation equality epoch $a_{\rm eq}$, and the sound horizon $r_s$ can increase because of the lower early expansion rate. For CMB measurements that tightly constrain the acoustic angular scale $\theta_* = r_s/D_A$, we can either increase the CDM fraction to shift the matter-radiation equality to an earlier epoch or increase the comoving distance $D_A$ (which may be achieved by decreasing the Hubble constant) to the last scattering surface. Therefore, there is a correlation between $\Omega_a$ and $\Omega_c$ and an anti-correlation between $\Omega_a$ and the dimensionless Hubble constant $h$ for the CMB constraints in purple lines.

\textbf{\textit{Data constraints on the axion density parameter. --}} The forecasts suggest that the FRB distance measurements could achieve a sensitivity of $\Omega_a \sim \mathcal{O}(10^{-4})$ under the assumed model. To check the potential constraining power offered by the FRBs, we apply the aforementioned method to the observational datasets including 137 LFRBs~\cite{frbcross1,DMRD1,DMRD2}, 2324 NLFRBs~\cite{DMRD3}, the Planck 2018 CMB power spectra~\cite{pkcmb}, BAO measurements of dark energy spectroscopic instrument (DESI) data release 2~\cite{bao}, 1820 supernova distance modulus measurements from DES-SN5YR~\cite{sn,sn2}, and 39 cosmic chronometer data samples~\cite{DMRD1}. The data analysis details are discussed in Appendix \ref{dataanalysis}. 

We obtain a stringent limit of $\Omega_a<1.4 \times 10^{-3}$ at $m_{\rm ax} \sim 10^{-30}{\,}\mbox{--}{\,}10^{-29}{\,}{\rm eV}$ from the combined dataset of CMB+BAO+SN+CC (in dark gray bars in Fig. \ref{dataconstraints}). Although CMB has the dominant sensitivity and can rule out most of the parameter space, adding 137 LFRBs can effectively lower the upper bound at $m_{\rm ax}=10^{-32}{\,}{\rm eV}$ by 10\%, illustrating the complementary constraining power of the FRB data. In addition, by adding both datasets of the LFRBs and NLFRBs (in purple bars), we achieve the tightest limit $\Omega_a<1.1 \times 10^{-3}$ which improves the constraints of traditional probes by 27\% at $m_{\rm ax}\sim 10^{-30}\mbox{--}10^{-29}{\,}{\rm eV}$. With large FRB samples in the future, as we have discussed for Fig. \ref{futureconstraints}, the constraining power of joint LFRB+NLFRB could surpass that of the CMB in the low mass window around $m_{\rm ax}=10^{-32}{\,}{\rm eV}$ under the forecast assumptions. Combining the future FRB datasets with the standard probes, we can significantly reduce the upper bounds of $\Omega_a$ at $m_{\rm ax}=10^{-32}{\,}{\rm eV}$. 

Although the fractional FRB-DM changes introduced by axion DE could be degenerate with those predicted by the $w_0w_a$CDM and interacting dark matter and dark energy models~\cite{cpl1,cpl2,idmde}, the mass-dependent transition feature of axion DE can be identified from the precise distance measurements as found in~\cite{liuqianshuo}. Moreover, the future FRB rotation measures and small-scale matter clustering can distinguish the axion DE signatures from the other dynamical DE models and the preference for the axion DE model can be quantitatively assessed by Bayes factors.

\textbf{\textit{Conclusions. --}} Axions with extremely low masses can behave like dark energy in the early universe but can transform to a dark-matter-like component in the late universe, manifesting a feature of dynamical dark energy (DDE). Constraining axion dark energy could help clarify the nature of DDE. If the axion DE did exist, it can affect both the background evolution and perturbations of our universe, leaving characteristic signatures on the cosmological distance measurements. With sufficiently large samples, the FRB measurements could provide precise complementary information on the expansion history. We analyzed the FRB DM datasets and obtained an upper bound of $\Omega_a<1.1 \times 10^{-3}$ on the axion density parameter at the mass window $m_{\rm ax} \sim 10^{-30}{\,}\mbox{--}{\,}10^{-29}{\,}{\rm eV}$ by jointly analyzing the FRB DM measurements with the standard cosmological probes. Furthermore, we analyzed the mock FRB data for future large-catalogue scenarios and found that, under the adopted assumptions, the FRB datasets could reach a sensitivity of $\Omega_a \sim \mathcal{O}(10^{-4})$ around $m_{\rm ax}=10^{-32}{\,}{\rm eV}$, surpassing the sensitivities of the traditional-probe benchmarks considered here. This work demonstrates that FRB-based distance measurements can open a new avenue for probing the extremely faint axion DE signatures in the mass regime around $m_{\rm ax}=10^{-32}{\,}{\rm eV}$ complementing traditional measurements. Achieving this sensitivity in practice will be crucial for understanding the nature of dark energy.

\section*{Acknowledgments}

We are grateful for the helpful discussions with Xue-Feng Wu. This work was supported by the National
Natural Science Foundation of China (grant No. 12393812) and the Strategic Priority Research Program of the Chinese
Academy of Sciences (grant No. XDB0550300). C. F. acknowledges the support from USTC. We acknowledge the use of code \texttt{axionCAMB}.

\bibliography{frbaxions}

\onecolumngrid\clearpage

\renewcommand{\thepage}{S\arabic{page}}
\renewcommand{\thetable}{S\Roman{table}}
\renewcommand{\thefigure}{S\arabic{figure}}
\setcounter{section}{0}
\setcounter{figure}{0}
\setcounter{table}{0}
\setcounter{page}{1}
\setcounter{equation}{0}

\begin{widetext}
\begin{appendix}

\vspace{0.8cm}

\section{Theoretical model of axion dark energy}

\label{ademodel}

\vspace{0.1cm}

The axions can be described by a scalar field $\phi$, and the Lagrangian of axions is $\mathcal{L} \sim -g^{\mu\nu}\partial_\mu\phi\partial_\nu\phi/2-V_a(\phi)$ where the potential is $V_a(\phi)=m^2_{\rm ax}f^2_a[1-\cos(\theta_a)]^n$ with $\theta_a=\phi/f_a$. Here $m_{\rm ax}$ is the axion mass and $f_a$ is the symmetry-breaking scale. When $n\ge2$, the oscillation-averaged scalar field behaves as a radiation-like component such as the early dark energy~\cite{ede}. In this work we consider the case when $n=1$ to describe either dark matter or dark energy (DE). In the quadratic approximation, the background equation of motion of axions is given by the Klein-Gordon equation 
\begin{equation}
    \ddot\phi+2\mathcal{H}\dot\phi+m_{\rm ax}^2a^2\phi=0,
\end{equation}
and the perturbations $\delta\phi$ can be solved by approximating the cosine potential to quadratic order, i.e., $V_a=m_{\rm ax}^2\phi^2/2$, around the minimum. 
Here, we denote the conformal time derivative as $\dot{}=d/d\tau$ and define $\mathcal{H}=aH$. We can solve this equation with the initial conditions $\phi_{\rm in}={\rm const}$ and $\dot\phi_{\rm in}\simeq0$, where the initial amplitude is determined by the present-day axion density parameter $\Omega_a$. The approximate onset of oscillations can be estimated from $m_{\rm ax}=3H(a_{\rm osc})$~\cite{renee}. We show the background evolution of $\phi$ in Fig. \ref{uladynamics} for the ultralight masses at $10^{-33}{\,}{\rm eV}<m_{\rm ax}<10^{-28}{\,}{\rm eV}$. 

The energy density of the axion DE is approximately constant like the cosmological constant $\Lambda$ initially but would decay as $\rho_{\rm ax} \sim a^{-3}$ as shown in the right panel of Fig. \ref{uladynamics}. The axion DE component can make the background expansion deviate from the ${\rm {\Lambda}CDM}$ scenario since the expansion rate is determined by 
\begin{equation}
    3M_{\rm pl}^2H^2=\rho_{m,0}a^{-3}+\rho_{\gamma\nu,0}a^{-4}+\rho_{\Lambda,0}+\rho_{\rm ax}(a),
\end{equation}
where $\rho_{m,0}$, $\rho_{\gamma\nu,0}$ and $\rho_{\Lambda,0}$ refer to the present-day energy densities of matter excluding axions, radiation and dark energy, respectively. We neglect the curvature. Here, $M_{\rm pl}$ is the reduced Planck mass $2.44 \times 10^{18}{\,}{\rm GeV}$.

\vspace{0.8cm}

\section{Likelihood functions of LFRBs and NLFRBs}

\label{dataanalysis}

\vspace{0.1cm}

For a given parameter set $\bm{\theta}$ and a redshift $z$, we approximate ${\mathrm{DM}}_{\mathrm{IGM}}$ as Gaussian distributed, i.e., 
\begin{equation}
	p(\dm_{\rm IGM})=\frac{1}{\sqrt{2{\pi}}{\sigma}_{\mathrm{IGM}}(\bm{\theta},z)}\exp{\left[-\frac{{(\dm_{\rm IGM}-{\overline{\mathrm{DM}}}_{\mathrm{IGM}}(\bm{\theta},z))}^2}{2{\sigma}_{\mathrm{IGM}}^2(\bm{\theta},z)}\right]},
\end{equation}
where ${\overline{\mathrm{DM}}}_{\mathrm{IGM}}$ is the mean value of ${\mathrm{DM}}_{\mathrm{IGM}}$ given by the Macquart relation 
\begin{equation}
    \overline{\dm}_{\rm IGM}(\bm{\theta},z)=\int \frac{\bar n_e(z)}{1+z}{\,}dl=\mathcal{A}\int_0^z \frac{\chi_e(z')(1+z')}{E(z')}{\,}dz'.
\end{equation}
Here, $\mathcal{A}=3cH_0\Omega_bf_{\rm IGM}/(8\pi Gm_p)$, $E(z)=H(z)/H_0$, $c$ is the light speed, $H_0$ is the Hubble constant, $\Omega_b$ is the energy density fraction of baryons, $f_{\rm IGM}$ quantifies the fractions of baryons in the IGM, and $m_p$ is the proton mass. The intrinsic line-of-sight scatter of the IGM DM is given by an empirical relation $\sigma_{\rm IGM}(\bm{\theta},z)=0.2{\,}\dm_{\rm IGM}(\bm{\theta},z)/z^{1/2}$. 

Meanwhile, we assume that ${\mathrm{DM}}_{\mathrm{HG}}$ obeys a lognormal distribution as 
\begin{equation}
	p(\dm_{\rm HG})=\frac{1}{\sqrt{2{\pi}}{{\sigma}}_{\mathrm{HG}}\dm_{\rm HG}}\exp{\left[-\frac{{(\ln{\dm_{\rm HG}}-\ln{{\overline{\mathrm{DM}}}_{\mathrm{HG}}})}^2}{2{{\sigma}}_{\mathrm{HG}}^2}\right]},
    \label{eq:DM_HG}
\end{equation}
where both $\sigma_{\rm HG}$ and $\overline{\dm}_{\rm HG}$ are free parameters. The latter denotes the median of the lognormal host-DM distribution. 

We define the DM of extragalactic origin as 
\begin{equation}
    {\mathrm{DM}}_{\mathrm{E}}={\mathrm{DM}}_{\mathrm{IGM}}+\frac{{\mathrm{DM}}_{\mathrm{HG}}}{1+z}.
\end{equation}
We adopt the YMW16 model to generate ${\mathrm{DM}}_{\mathrm{MW}}$ and set $65{\,}{\mathrm{pc{\cdot}cm^{-3}}}$ for the ${\mathrm{DM}}_{\mathrm{MW,halo}}$ for each FRB event. To approximate uncertainties in the total DM, $\dm_{\rm MW}$ and $\dm_{\rm MW, halo}$, we model the random error $\Delta \dm_{\rm E}$ from the Gaussian distribution $\mathcal{N}(0,{\sigma}_{\mathrm{inst}}^2+{\sigma}_{\mathrm{MW}}^2+{\sigma}_{\mathrm{MW,halo}}^2)$, where ${\sigma}_{\mathrm{MW,halo}}=15{\,}{\mathrm{pc{\cdot}cm^{-3}}}$ and $\sigma_{\rm inst}$ refers to the instrumental errors. Therefore, we can derive the $\dm_{\rm E}$ from the data $\dm_{\rm obs}$ as 
\begin{eqnarray}
    \dm_{\mathrm{E}}&=&{\mathrm{DM}}_{\mathrm{E, fid}}+{\Delta}{\mathrm{DM}}_{\mathrm{E}}={\mathrm{DM}}_{\mathrm{IGM}}+\frac{{\mathrm{DM}}_{\mathrm{HG}}}{1+z}+{\Delta}{\mathrm{DM}}_{\mathrm{E}}.
\end{eqnarray}
Define ${\sigma}_{\rm GD}^2=\sigma_{\rm IGM}^2(\bm{\theta},z)+\sigma_{\rm inst}^2+\sigma_{\rm MW}^2+\sigma_{\rm MW,halo}^2$. With all the definitions, we can express the conditional probability density of $\dm_{\rm E}$ at a given redshift $z$ as 
\begin{equation}
    p(\bm{\theta},\bm{D},z){\!}={\!}{\!}{\!}\int_{-\infty}^{+\infty}{\!}{\!}{\!}\frac{1}{2\pi{\sigma}_{\mathrm{HG}}{\sigma}_{\mathrm{GD}}}\exp{{\!}{\!}\left[-\frac{{({\mathrm{DM}}_{\mathrm{E}}-e^{\ln{\dm_{
    \rm HG
    }}}/(1+z)-{\overline{\mathrm{DM}}}_{\mathrm{IGM}}(\bm{\theta},z))}^2}{2{\sigma}_{\mathrm{GD}}^2}{\!}-{\!}\frac{{(\ln{\dm_{\mathrm{HG}}}-\ln{{\overline{\mathrm{DM}}}_{\mathrm{HG}}})}^2}{2{{\sigma}}_{\mathrm{HG}}^2}\right]}d{\ln{{\!}\dm_{\mathrm{HG}}}},
    \label{eq:DM_E}
\end{equation}
where $\bm{D}=({\mathrm{DM}}_{\mathrm{E}},{\sigma}_{\mathrm{inst}}^2+{\sigma}_{\mathrm{MW}}^2)$ is given by observational datasets, whereas for the mock data, we set ${\sigma}_{\mathrm{inst}}$, ${\sigma}_{\mathrm{MW}}$ and ${\sigma}_{\mathrm{MW,halo}}$ to zero. 

\begin{figure*}[tb]
	\centering
	\includegraphics[width=\linewidth]{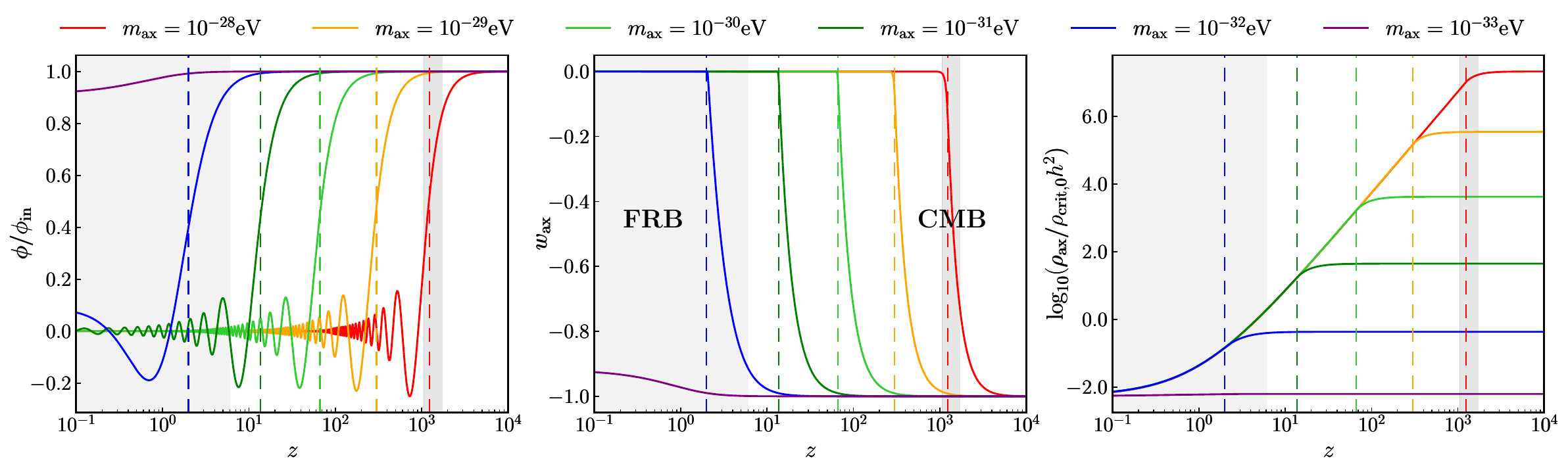}
	\caption{Time evolution of axions with ultralight masses. We show the evolution of the scalar field $\phi$, dark energy equation of state $w$ and the axion energy density $\rho$ in the left, middle and right panels, respectively. We solve the axion background evolution with the fiducial parameters $h=0.6731$, $f_{\mathrm{ax}}=0.1$, $\Omega_bh^2=0.02222$, and $\Omega_dh^2=\Omega_ch^2+\Omega_ah^2=0.1197$ for different axion masses. The field value is normalized by the initial value $\phi_{\mathrm{in}}$ which can be determined by $f_{\rm ax}$. The ‌vertical dashed lines that are estimated from $m_{\rm ax}=3H(z_{\rm osc})$ denote the epochs when the axions are converted from dark energy to dark matter. The oscillation redshift $z_{\mathrm{osc}}$ can fall within the redshift distribution of fast radio bursts in the late universe when the axion masses are smaller than $\sim 10^{-31}{\,}{\rm eV}$ as shown in the gray shaded region.}
	\label{uladynamics}
\end{figure*}

To account for the FRB redshift distribution $n(z)$, we obtain the joint probability density 
\begin{equation}
    G(\bm{\theta},\bm{D},z)=n(z)p(\bm{\theta},\bm{D},z).
    \label{eq:MDDM}
\end{equation}
Here $n(z)$ is normalized to unity over $0\leq z\leq z_{\rm max}$. 

Thus, the likelihood of $N$ FRBs is 
\begin{eqnarray}
  \ln\mathcal{L}_{\rm LFRB}(\bm{D}; \bm{\theta})&=&\sum_{k=1}^N\ln G(\bm{\theta},\bm{D}_{k}, z_{k})\nonumber\\
    &\sim&N\int_{0}^{z_{\mathrm{max}}}\int_{-\infty}^{+\infty}G(\bm{\theta}^{\ast},\bm{D}, z)\ln  G(\bm{\theta},\bm{D}, z){\,}d{{\mathrm{DM}}_{\mathrm{E}}}{\,}dz\nonumber\\
    &\sim&N\int_{0}^{z_{\mathrm{max}}}\int_{-\infty}^{+\infty} G({\bm{\theta}}^{\ast},\bm{D},z)\ln{p(\bm{\theta},\bm{D}, z)}{\,}d{{\mathrm{DM}}_{\mathrm{E}}}{\,}dz.
    \label{eq:like_mock_DM}
\end{eqnarray}
The second approximation drops a parameter-independent term when the redshift distribution is fixed. 

For non-localized FRBs (NLFRBs), the probability of detecting a $\dm_{\rm E}$ at all redshifts can be obtained by integrating the joint probability density in Eq. (\ref{eq:MDDM}) along the $z$ direction, and can be expressed as 
\begin{equation}
    G'(\bm{\theta},\bm{D})=\int_{0}^{z_{\mathrm{max}}}G(\bm{\theta},\bm{D},z){\,}dz.
    \label{eq:MDNDM}
\end{equation}
So the unbinned likelihood function for $N_{\rm DM}$ non-localized sources is 
\begin{eqnarray}
    \ln\mathcal{L}_{\rm NLFRB}(\bm{D}; \bm{\theta})&=&\sum_{k=1}^{N_{\rm DM}}\ln G'(\bm{\theta},\bm{D}_{k})
    \sim N_{\rm DM}\int_{-\infty}^{+\infty}G'(\bm{\theta}^{\ast},\bm{D})\ln G'(\bm{\theta},\bm{D}){\,}d{{\mathrm{DM}}_{\mathrm{E}}}.
    \label{eq:like_mock_nDM}
\end{eqnarray}

The likelihood function of the NLFRB can be exactly derived by assuming a Poisson distribution 
\begin{equation}
    \ln\mathcal{L}=\sum_k\left[b_k\ln{a_k}-a_k-\ln{(b_k!)}\right],
\end{equation}
where the index $k$ denotes $\dm$ bins, $a_k$ is the expected count predicted by the model for each bin, and $b_k$ is the number of events in each bin. Since the total number of events predicted by the model, i.e., the summation of $a_k$, is identically equal to $N$, and $\ln{(b_k!)}$ is irrelevant to the model, the only parameter-dependent term in each bin is $b_k\ln{a_k}$. With $a_k=N\int_{\mathrm{bin}\ k}G'(\bm{\theta},\bm{D}){\,}d\dm_{\rm E}$, this recovers the unbinned expression in the fine-bin limit. 

\begin{figure*}[tb]
	\centering
	\includegraphics[width=\linewidth]{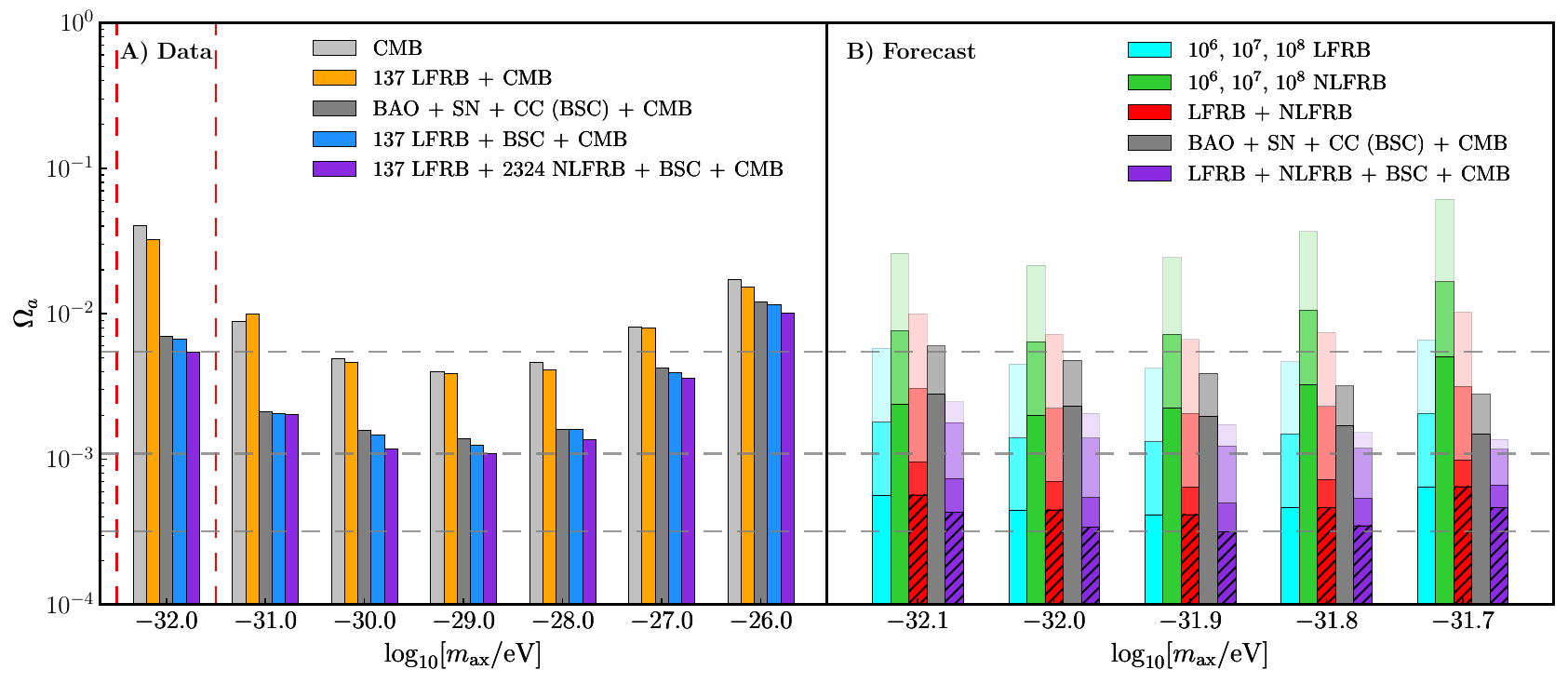}
	\caption{(\textit{Left}) Observational data constraints on the axion density parameter $\Omega_a$ in the mass range $10^{-32}{\,}{\rm eV} \le m_{\rm ax} \le 10^{-26}{\,}{\rm eV}$. At the mass around $10^{-29}{\,}{\rm eV}$, we obtain the most stringent limit of $\Omega_a \lesssim 1.1 \times 10^{-3}$ in our analysis. (\textit{Right}) Mock data constraints on $\Omega_a$ for the mass of $m_{\rm ax}=10^{-32}{\,}{\mathrm{eV}}$, at which large FRB samples could improve sensitivity to the axion DE under the forecast assumptions.}
	\label{dataconstraints}
\end{figure*}

\vspace{0.8cm}

\section{Derivation of the $\Omega_a-m_{\rm ax}$ relation in the GUT limit}

\label{GUTlimit}

\vspace{0.1cm}

The relic axion energy density is 
\begin{equation}
	\Omega_a=\frac{V_a(\phi_{\rm in})}{\rho_{\rm crit,0}}\min{\left\{1,\left(\frac{a_{\rm osc}}{a_0}\right)^3\right\}}=\frac{1}{2}\tilde{m}_{\rm ax}^2\tilde{f}_a^2{\theta}_a^2\frac{1}{3\tilde{H}_0^2}\min{\left\{1,\left(\frac{a_{\rm osc}}{a_0}\right)^3\right\}}.
    \label{eq:omegaa0}
\end{equation}
Here $a_0=1$, $\theta_a$ is the initial misalignment angle, $\tilde{m}_{\rm ax}=m_{\rm ax}/M_{\rm pl}$ is the dimensionless axion mass, $\tilde{f}_a=f_a/M_{\rm pl}$ is the dimensionless symmetry breaking scale, and $\tilde{H}=Ht_{\rm pl}$ is the dimensionless Hubble parameter. The reduced Planck length, time and mass are defined as $L_{\rm pl}=\sqrt{8{\pi}{\hbar}G/c^3}=8.09 \times 10^{-33}{\,}{\rm cm}$, $t_{\rm pl}=\sqrt{8{\pi}{\hbar}G/c^5}=2.70 \times 10^{-43}{\,}{\rm s}$, and $M_{\rm pl}=\sqrt{{\hbar}c^5/(8{\pi}G)}=2.44 \times 10^{18}{\,}{\rm GeV}$. We assume the symmetry breaking scale is $f_a \sim M_{\rm GUT} \simeq 1.6 \times 10^{16}{\,}{\rm GeV}$ according to the supersymmetric SU(5) model, and choose the maximum initial misalignment angle $\theta_a=\pi$. 

With these definitions, we can express the Friedmann equation as 
\begin{equation}
	3\tilde{H}^2=\tilde{{\rho}}_{\mathrm{ax}}(a)+3\left(\Omega_m\tilde{H}_0^2a^{-3}+\Omega_{\gamma\nu}\tilde{H}_0^2a^{-4}-\tilde{k}a^{-2}+\Omega_{\Lambda}\tilde{H}_0^2\right),
\end{equation}
where $\Omega_m$, ${\Omega}_{\gamma\nu}$ and ${\Omega}_{\Lambda}$ refer to the present-day energy density fractions of matter excluding axions, radiation and dark energy, respectively, and $\tilde{{\rho}}_{\mathrm{ax}}(a)={\rho}_{\mathrm{ax}}(a)/(M_{\rm pl}/L_{\rm pl}^3)$ is the dimensionless energy density of axions. Here we set the dimensionless curvature $\tilde{k}=kL_{\rm pl}^2$ to be $0$. We estimate the axion abundance generated at the GUT scale with the following fiducial parameters $h=0.6731$, $\Omega_mh^2=0.1419$, and $T_{\gamma,0}=2.726{\rm K}$. Also, we neglect the $\tilde{{\rho}}_{\mathrm{ax}}(a)$ term in the Friedmann equation. The present-day energy density fraction of radiation is 
\begin{equation}
	{\Omega}_{\gamma\nu}=\frac{{\rho}_{\gamma\nu,0}}{{\rho}_{\rm crit,0}}=\frac{{\pi}^2}{15}{\left(\frac{k_BT_{\gamma,0}}{M_{\rm pl}}\right)}^4\frac{1}{3\tilde{H}_0^2}\left[1+\frac{7}{8}g_{\nu}{\left(\frac{T_{\nu,0}}{T_{\gamma,0}}\right)}^4\right],
\end{equation}
where $k_B$ is the Stefan-Boltzmann constant, $g_{\nu}=3.044$ is the total relativistic degree of freedom of neutrinos, and $T_{\nu,0}/T_{\gamma,0}={\left(\frac{4}{11}\right)}^{1/3}$. By defining $v_a^2=\frac{1}{6}\tilde{f}_a^2{\theta}_a^2$, we solve for $a_{\rm osc}$ with the equation $\tilde{m}_{\rm ax}=3\tilde{H}(a_{\rm osc})$, which can be further simplified as 
\begin{equation}
    \tilde{m}_{\rm ax}=3\tilde{H}_0\left[t^2\left(\Omega_m+t^{2/3}\Omega_{\gamma\nu}\right)+\Omega_{\Lambda}\right]^{1/2}.
    \label{eq:GUT}
\end{equation}

Thus, the resulting axion abundance is $\Omega_a=v_a^2\tilde{H}_0^{-2}\tilde{m}_{\rm ax}^2t^{-2}$, where $t^2=\tilde{m}_{\rm ax}^2v_a^2/(\Omega_a\tilde{H}_0^2)={(a_0/a_{\rm osc})}^3 \ge 1$. Eq. \eqref{eq:GUT} can be reduced to $\Omega_a \propto m_{\rm ax}^{1/2}$ at the radiation-dominated epoch ($2\log_{10}{t}>10.60$ and $m_{\rm ax}>10^{-27.2}{\,}{\rm eV}$). At the matter-dominated epoch ($0.34<2\log_{10}{t}<10.60$ and $10^{-32.3}{\,}{\rm eV}<m_{\rm ax}<10^{-27.2}{\,}{\rm eV}$), Eq. \eqref{eq:GUT} is reduced to a constant $\Omega_a$. For masses at $m_{\rm ax}<10^{-32.4}{\,}{\rm eV}$, the fraction becomes $\Omega_a=v_a^2\tilde{H}_0^{-2}\tilde{m}_{\rm ax}^2$.

\vspace{0.8cm}

\section{Observational datasets}
\label{datasets}

\vspace{0.1cm}

In this work, we constrain the axion DE by analyzing the FRB DMs and the standard cosmological measurements. We describe each dataset as follows. 

\textbf{\textit{Localized Fast Radio Bursts} (LFRB)}. We use the localized FRB DM measurements from~\cite{frbcross1,DMRD1,DMRD2} and adopt the selection criteria following~\cite{DMRD1}, i.e., selecting the sources with ${\mathrm{DM}}_{\mathrm{tot}}-{\mathrm{DM}}_{\mathrm{MW}}>100{\,}{\mathrm{pc{\cdot}cm^{-3}}}$ and excluding FRB20190520B and FRB20220831A to reduce potential systematic effects. After applying the selection criteria, we obtain 137 localized FRB sources. We calculate ${\mathrm{DM}}_{\mathrm{MW}}$ using the YMW16 model with the standard deviations modeled with 30\% fractional uncertainties relative to their estimated values as~\cite{DMRD1,DMRD2}, and set ${\mathrm{DM}}_{\mathrm{MW,halo}}$ and ${\sigma}_{\mathrm{MW,halo}}$ to $65{\,}{\pm}{\,}15{\,}{\mathrm{pc{\cdot}cm^{-3}}}$. 

\textbf{\textit{Non-Localized Fast Radio Bursts} (NLFRB)}. The non-localized FRB data released are taken from CHIME Catalog II~\cite{chimefrb2}. Specifically, we obtain ${\mathrm{DM}}_{\mathrm{inst}}$ from the \texttt{fitburst} routine, and calculate ${\mathrm{DM}}_{\mathrm{MW}}$ using the YMW16 model. In addition, we also apply the selection criteria following~\cite{DMRD3}: (1) satisfying \texttt{excluded\_flag{\,}={\,}0}; (2) removing localized FRBs; (3) only accounting once for repeating events and setting ${\mathrm{DM}}_{\mathrm{inst}}$ and ${\mathrm{DM}}_{\mathrm{MW}}$ to averaged values; (4) signal-to-noise ratio (SNR) larger than $10$ and scattering timescales shorter than $10{\,}{\rm ms}$; (5) satisfying ${\mathrm{DM}}_{\mathrm{tot}}>1.5{\,}{\mathrm{DM}}_{\mathrm{MW}}$ to favor an extragalactic origin; and (6) satisfying ${\mathrm{DM}}_{\mathrm{tot}}-{\mathrm{DM}}_{\mathrm{MW}}>100{\,}{\mathrm{pc{\cdot}cm^{-3}}}$ to ensure compatibility with the hypothesized ${\mathrm{DM}}_{\mathrm{MW,halo}}$ value. Finally, we construct a sample with 2324 non-localized FRBs. In this work, we conservatively assume a constant selection function over ${\mathrm{DM}}_{\mathrm{E}}$. 

\textbf{\textit{Baryon Acoustic Oscillations} (BAO)}. Seven BAO measurements ($N_{\rm BAO}=7$) are taken from DESI DR2. We use $D_V/r_d$ for the tracer BGS and $(D_M/r_d,D_H/r_d)$ for other tracers. We define $\bm{\Delta}={(D_V/r_d)}_{\mathrm{Data}}-{(D_V/r_d)}_{\mathrm{Model}}$ for the tracer BGS and $\bm{\Delta}={(D_M/r_d,D_H/r_d)}_{\mathrm{Data}}-{(D_M/r_d,D_H/r_d)}_{\mathrm{Model}}$ for other tracers. With the full covariance matrix $\bm{C}_{\mathrm{BAO}}$ accounting for the correlations among the distance measurements, we can express the BAO likelihood function as 
\begin{equation}
	-2\ln\mathcal{L}_{\mathrm{BAO}}{\,}=\sum_{k=1}^{N_{\rm BAO}}\bm{\Delta}_k^{\mathrm{T}}\bm{C}_{\mathrm{BAO},k}^{-1}\bm{\Delta}_k.
\end{equation}

\textbf{\textit{Supernovae Type Ia} (SNe Ia)}. 1820 SNe Ia data are taken from DES-SN5YR. To account for the unknown absolute magnitude $M_0$, we marginalize it and express the SN likelihood function as 
\begin{equation}
	-2\ln\mathcal{L}_{\mathrm{SN}}{\,}=\left[\bm{\Delta}^{\mathrm{T}}\bm{C}_{\mathrm{SN}}^{-1}\bm{\Delta}-\frac{{(\bm{1}^{\mathrm{T}}\bm{C}_{\mathrm{SN}}^{-1}\bm{\Delta})}^{2}}{\bm{1}^{\mathrm{T}}\bm{C}_{\mathrm{SN}}^{-1}\bm{1}}\right],
\end{equation}
where $\bm{\Delta}=\bm{\mu}_{\mathrm{Data}}-\bm{\mu}_{\mathrm{Model}}$, $\bm{1}$ is a vector with the same dimension as the data. $\bm{C}_{\mathrm{SN}}$ is the covariance matrix including all statistical and systematic uncertainties with the dimension of $1820{\times}1820$. In addition, we test 1701 SNe Ia data taken from Pantheon+, and the results show no significant difference. In this work, we choose DES-SN5YR to be the baseline dataset. 

\textbf{\textit{Cosmic Chronometers} (CC)}. 39 CC data ($N_{\rm CC}=39$) are taken from~\cite{DMRD1}. We define $\bm{\Delta}=\bm{H}_{\mathrm{Data}}-\bm{H}_{\mathrm{Model}}$. With the diagonal covariance matrix $\bm{C}_{\mathrm{CC}}$, we can express the CC likelihood function as 
\begin{equation}
	-2\ln\mathcal{L}_{\mathrm{CC}}{\,}=\sum_{k=1}^{N_{\rm CC}}\bm{\Delta}_k^{\mathrm{T}}\bm{C}_{\mathrm{CC},k}^{-1}\bm{\Delta}_k.
\end{equation}

\textbf{\textit{Cosmic Microwave Background} (CMB)}. We use $TT$, $EE$, and $TE$ power spectra from Planck 2018 data release and use \texttt{CLIK} tool to calculate the CMB likelihood function $\mathcal{L}_{\mathrm{CMB}}$. In this work, we analyze the CMB power spectra $C_{\ell}^{TT}(2 \le \ell \le 2508)$, $C_{\ell}^{EE}(2 \le \ell \le 1996)$, $C_{\ell}^{TE}(30 \le \ell \le 1996)$ at different multipole ranges. The Planck absolute calibration parameter $A_{\rm planck}$ is varied while other nuisance parameters are fixed at the best-fit values. 

As a consistency check of our pipeline, we generate mock data for the FRBs and traditional measurements. Fig. \ref{fig:mock_total_t} shows that all the inferred parameters are consistent with the fiducial values. The posterior distributions derived from observational datasets are shown in Fig. \ref{fig:ob_1e-29eV} and Fig. \ref{fig:ob_total}. 

\begin{figure}[htb]
	\centering
	\includegraphics[width=\linewidth]{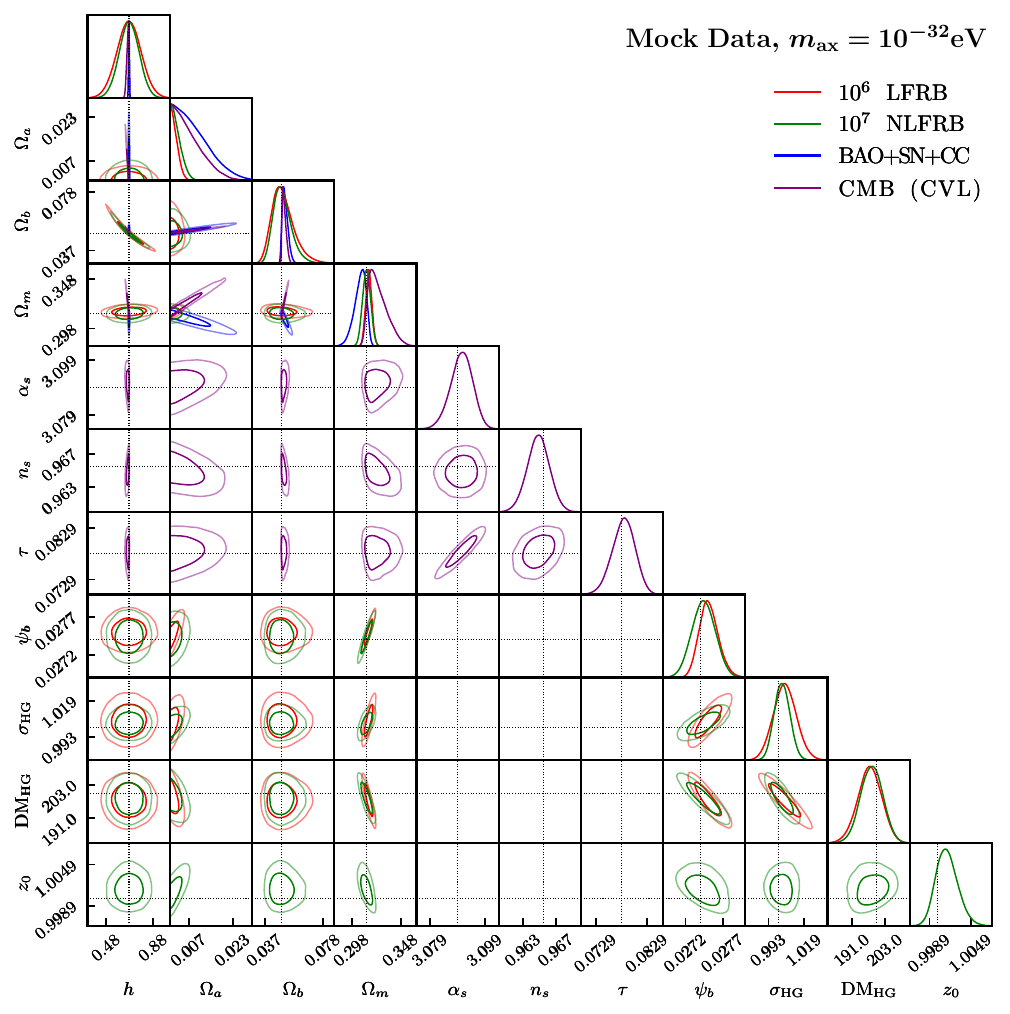}
	\caption{Posterior distributions of different parameters at $m_{\rm ax}=10^{-32}{\,}{\mathrm{eV}}$. We generate different mock datasets and validate that the Bayesian inference method adopted in this work can produce consistent results with the fiducial models. Here, the symbol $\alpha_s=\ln{(10^{10}A_s)}$ with $A_s$ being the amplitude of the primordial curvature perturbation and $\psi_b$ refers to $\Omega_bf_{\rm IGM}h$.}
	\label{fig:mock_total_t}
\end{figure}

\begin{figure}[htb]
	\centering
	\includegraphics[width=\linewidth]{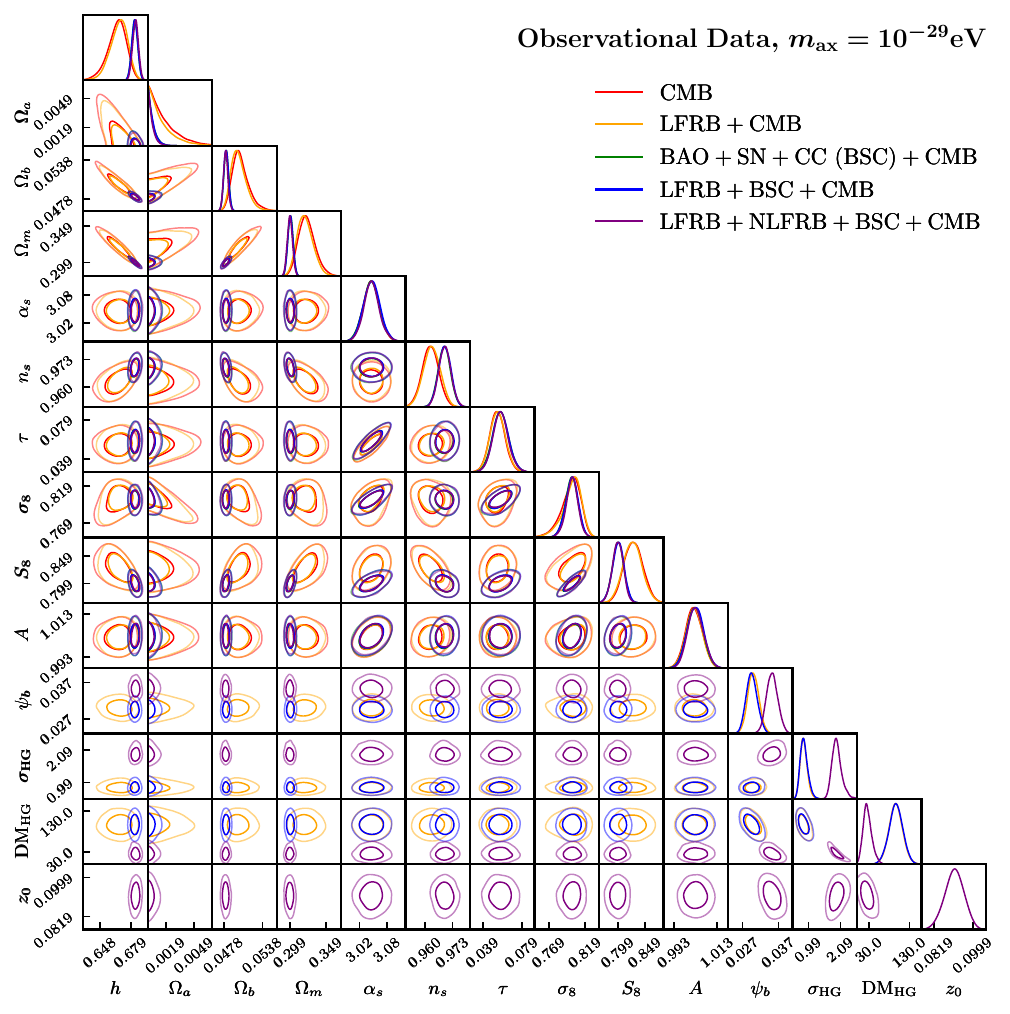}
	\caption{Observational data constraints at $m_{\rm ax}=10^{-29}{\,}{\mathrm{eV}}$. We can find that combining BAO+SN+CC with CMB can significantly improve the constraints of $\Omega_a$ obtained by CMB alone, and LFRB and NLFRB can further improve the constraints.}
	\label{fig:ob_1e-29eV}
\end{figure}

\begin{figure}[htb]
	\centering
	\includegraphics[width=\linewidth]{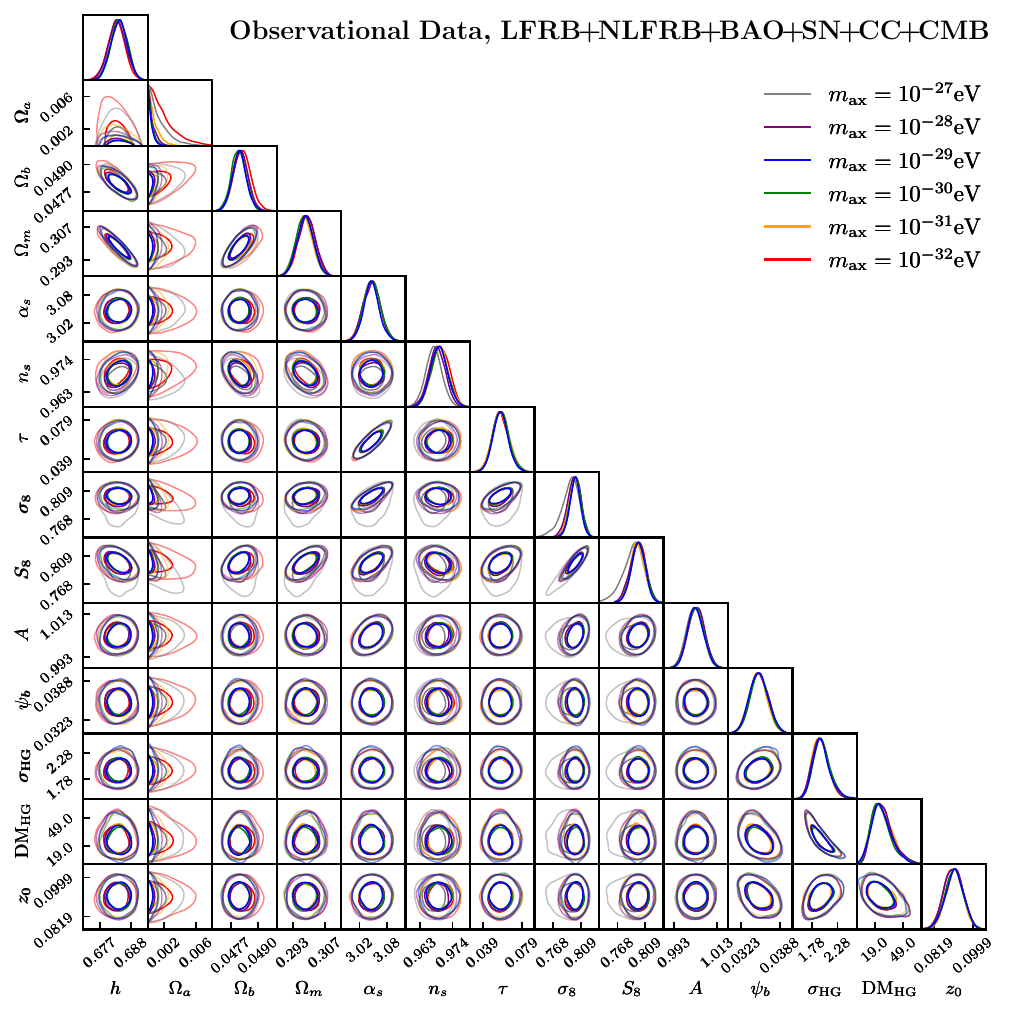}
	\caption{Observational data constraints at the ultralight mass window when combining all the datasets utilized in this work. By employing the likelihood functions above, we can obtain the most stringent constraint $\Omega_a \sim 1.1 \times 10^{-3}$ at $\sim 10^{-29}{\,}{\mathrm{eV}}$.}
	\label{fig:ob_total}
\end{figure}

\clearpage

\end{appendix}
\end{widetext}

\end{document}